\documentclass[12pt]{article}

\usepackage[utf8]{inputenc}
\usepackage[T1]{fontenc}
\usepackage{amsmath, amssymb, amsthm}
\usepackage{mathtools}
\usepackage{bm}
\usepackage[margin=1in]{geometry}
\usepackage{graphicx}
\usepackage{booktabs}
\usepackage{array}
\usepackage{xcolor}
\usepackage{tcolorbox}
\usepackage{enumitem}
\usepackage{caption}
\usepackage{authblk}
\usepackage{hyperref}
\hypersetup{colorlinks=true, linkcolor=black, citecolor=black, urlcolor=blue}
\usepackage{caption}
\usepackage[table]{xcolor}
\usepackage{colortbl}
\usepackage{longtable}
\usepackage{lineno}
\definecolor{invar}{RGB}{210,235,215}
\definecolor{flip}{RGB}{250,215,215}
\definecolor{hdr}{RGB}{46,90,136}
\definecolor{blockbg}{RGB}{235,235,235}
\newcommand{\INV}{\cellcolor{invar}\scriptsize\textbf{INV.}}
\newcommand{\OPP}{\cellcolor{flip}\scriptsize\textbf{OPP.}}
\usepackage{verbatim}

\newtcolorbox{finding}[1][]{
  colback=orange!6, colframe=orange!55!black, boxrule=0.6pt,
  left=8pt, right=8pt, top=6pt, bottom=6pt, #1}

\newtcolorbox{authornote}[1][]{
  colback=blue!4, colframe=blue!40!black, boxrule=0.6pt,
  left=8pt, right=8pt, top=6pt, bottom=6pt, #1}

\newcommand{\R}{\mathbb{R}}
\newcommand{\Deff}{D_{\mathrm{eff}}}
\newcommand{\dmax}{d_{\max}}

\title{\textbf{Stimulus-Evoked Network Dynamics in Human Cortical Organoids: An Invariant Synchronous Response, Frequency-Dependent Bidirectional Plasticity, and the Reproducibility of Organoid Intelligence}}

\author[1,*]{Esmaeil S. Nadimi}
\author[2]{Anne W. Mikkelsen}
\author[1]{Vinay C. Gogineni}
\author[1]{Jan-Matthias Braun}
\author[2]{Sissel I. Schmidt}
\author[1]{Victoria Blanes-Vidal}
\author[2]{Martin Røssel Larsen}
\author[2]{Helle Bogetofte}
\affil[1]{Applied AI and Data Science Unit, Maersk Mc-Kinney Moller Institute, Faculty of Engineering, University of Southern Denmark}
\affil[2]{Biomedical Mass Spectrometry and System Biology Unit, Department of Biochemistry and Molecular Biology, Faculty of Science, University of Southern Denmark}
\affil[*]{Corresponding author: esi@mmmi.sdu.dk}
\date{}

\begin{document}
\maketitle

\begin{abstract}
\noindent
Human cortical organoids are increasingly used as computational substrates in organoid intelligence, where patterned electrical stimulation is used to train networks, and their evoked responses are read out to classify inputs or drive behaviour. This premise assumes that stimulus-evoked plasticity is a stable, reliable property of the tissue. We tested this assumption directly by characterizing stimulus-evoked network dynamics in human cortical organoids on high-density microelectrode arrays under two stimulation regimes differing in their intra-burst frequency. We first developed a graph-computational framework to quantify stimulus-evoked signal propagation. Applied across both regimes, this framework revealed that the evoked response was a fast, near-synchronous, network-wide burst with no measurable outward propagation. Against this invariant backdrop, the direction of stimulation-induced plasticity was regime-dependent. Under a high-frequency burst regime (ten pulses at 1 kHz), repeated stimulation progressively depressed and spatially contracted the evoked response. Under a low-frequency burst regime (ten pulses at 20 Hz), the same measures instead showed facilitation. The evoked response grew across stimuli with the response starting weaker and building. Our results highlight the importance of characterizing activity-dependent changes in network responsiveness when using human cortical organoids to investigate neuronal function and biological computing.

\end{abstract}


\section{Introduction}

\subsection{Organoid intelligence and the assumption of reliable plasticity}

The human cerebral cortex performs adaptive computation through distributed, recurrent neural circuits that self-organize through development and adapt through activity-dependent plasticity \cite{Smirnova2023}. Human cortical organoids reproduce key features of this early circuitry, such as excitatory–inhibitory diversity, radial organization, and spontaneous network activity~\cite{Trujillo2019,Sharf2022}. Interfaced with high-density microelectrode arrays (HD-MEAs) that permit simultaneous focal stimulation and large-scale recording have given rise to the emerging field of organoid intelligence (OI), i.e., the use of living neural tissue as a trainable computational substrate~\cite{Smirnova2023,Smirnova2024,Cai2023,BrownVarghese2026}. OI now spans reservoir-computing classification of speech~\cite{Cai2023}, closed-loop training of neuronal cultures to control a simulated game~\cite{Kagan2022}, goal-directed learning in cortical organoids~\cite{Robbins2026}, and sequence-specific synchronization of connected organoid assemblies \cite{DuenkiIkeuchi2026}.

\noindent Every one of these demonstrations rests on a shared and largely unexamined premise that, first, the tissue's stimulus-evoked response is a reliable and reproducible substrate for computation and second, repeated stimulation reshapes the network in a stable, characterizable direction that can encode inputs or store task-relevant states. Yet the plastic changes that stimulation induces in organoids are themselves sensitive to how the stimulation is delivered, and the field has not systematically established how robust the direction and magnitude of these changes are to variation in stimulation parameters and developmental stage. If the sign of the evoked plasticity, i.e., whether repeated stimulation strengthens or weakens the response, depends on parameters that differ across laboratories and are often incompletely reported, then results built upon it may be individually valid but mutually incomparable, a reproducibility concern for the field as a whole \cite{Smirnova2024New}.

\noindent This study addresses this gap directly. We combine a graph-computational framework for characterizing the evoked response with a longitudinal, two-regime stimulation design, asking two complementary questions. First, what features of the stimulus-evoked response are invariant across stimulation regimes; and second, how the direction and magnitude of stimulation-induced plasticity depend on the stimulation regime.

\subsection{A two-regime longitudinal design}

To probe both questions, we characterized stimulus-evoked activity longitudinally under two stimulation regimes that differ principally in their intra-burst frequency structure. In a high-frequency regime, bursts of ten pulses were delivered at approximately 1 kHz, while in a low-frequency regime, bursts of ten pulses were delivered at 20 Hz, a rate in the range associated with Hebbian potentiation protocols. The two regimes were applied to separate cohorts of air–liquid interface forebrain organoids (ALI-FOs) that also differed in stimulus amplitude. 
Repeated daily stimulation could, in principle, potentiate the evoked response, depress it, or leave it governed primarily by ongoing developmental maturation ~\cite{Osaki2024,Chow2025preprint,AlamElDin2025}. Distinguishing these possibilities, and asking whether the outcome is consistent across regimes, is the longitudinal aim of this work. Within the high-frequency cohort, we additionally included a developmentally-matched, stimulation-naive control organoid, recorded spontaneously and stimulated only once at the end of the series, to separate the effects of stimulation history from those of maturation.

\section{Methods}

\subsection{Organoid differentiation}

The IMR90-4 iPSC line was cultured in mTeSR Plus medium (\#100-0276, Stem Cell Technologies) on tissue culture-treated plates coated with Growth factor reduced Matrigel (\#356230, Corning) with daily medium change. Passaging was performed by washing with calcium- and magnesium-free PBS (\#14190-094, Gibco) and incubating with Gentle cell dissociation (GCD) reagent (\#100-0485, SCT) for 6-7 min at RT. The GCD reagent was removed and the cells were dissociated in fresh mTeSR Plus medium and transferred to new Matrigel coated plates.
Organoid differentiation was performed using the Dorsal Forebrain Organoid Differentiation Kit (\#08620, SCT) according to the manufacturer instruction with minor modifications. Differentiation was initiated with $2.5 \times 10^6$ iPSCs per AggrewellTM 800 (\#34811, SCT) with 50 µM ROCK inhibitor (\#72304, Stem Cell Technologies). After transfer of organoids from Aggrewells to NuncTM non-treated 6-well plates (\#150239, Thermo Scientific) on day 6, plates were incubated on a Celltron orbital shaker (Infors HT) at 57 rpm in an incubator at $37^\circ\text{C}$ and 5\% CO\textsubscript{2}. 

\noindent The IMR90-4 used in this study were purchased from WiCell technologies, which are commercially available human iPSC lines and are approved to be used by the Danish Scientific Ethics Committee (VEK). All methods were carried out in accordance with relevant guidelines and regulations following Danish laws, and the experiments were approved by the University of Southern Denmark. A specific ethical approval was not required to use the WiCell iPSC IMR90-4 (WISCi004-B) line, as it is an established, commercially distributed, de-identified human iPSC line approved by the Danish Scientific Ethics Committee (VEK). WiCell technologies confirm that informed consent was obtained from all subjects and/or their legal guardian(s).

\subsection{ALI-FO generation}

Between day 40-45, dorsal forebrain organoids (FOs) were sliced on a vibratome (\#VT1000S, Leica) into 300 µm sections and transferred to Millicell cell culture inserts (\#PICM0RG50, Millipore) with Serum-Free Slice Culture medium beneath (SFSCM): Neurobasal medium (\#21103-049, Gibco) with 1:50 (v/v) B-27 (\#17504-044, Gibco), 1x (v/v) GlutaMAX (\#35050-038, Thermo Scientific), 1:100 (v/v) penicillin-streptomycin (\#15140-122, Gibco) and 1:500 (v/v) Fungin (\#ant-fn-2, InvivoGen). Starting from day 48 the medium was supplemented with 0.2 µM L-ascorbic acid (AA) (\#A4544, Merck), 20 ng/mL BDNF (\#78133.1, SCT) and 20 ng/mL GDNF (\#78139.1, SCT). After two weeks, the base medium was gradually exchanged from SFSCM to BrainPhys Neuronal medium (containing SM1 Supplement and N2 Supplement-A) (\#05793, Stem Cell Technologies) over a 3-week period: 1st week 75\% SFSCM/25\% BrainPhys, 2nd week 50\%:50\%, and 3rd week 25\%/75\% \cite{Giandomenico2019}. The air–liquid interface slice-culture paradigm exposes one organoid surface to air while maintaining contact with the culture medium, improving oxygenation, neuronal survival, and axonal outgrowth relative to submerged culture \cite{Giandomenico2019}.

\subsection{Preparations, stimulation regimes, and recordings}
On day 80, ALI-FOs were transferred to Accura HD-MEA cartridges (3Brain), which had been coated over night with 100 $\mu$g/ml poly-l-lysine (\#P1274, Sigma), washed $\times 3$ with PBS and coated over night with 50 $\mu$g/ml laminin (\#L2020, Sigma). The laminin was removed and ALIFOs were placed gently on the recording area using a sterile spatula and all remaining liquid removed. Attachment of the ALI-FOs to the recording area was promoted by stepwise addition of small amounts of medium (10-100 $\mu$l) with 5-10 min incubation periods in between. When attachment of the ALIFOs was ensured, the cartridge reservoir was filled with 1.5 ml medium. The ALI-FOs were cultured on the HD-MEA cartridges with medium change every 2-3 days.

\noindent Evoked activity was recorded from the ALI-FOs starting from day 89-90 on 3Brain HD-MEAs with 4096 electrodes in a 64 × 64 grid ~\cite{Berdondini2009,Amin2016,Schroter2025,Brain}. The air–liquid interface slice-culture paradigm exposes one organoid surface to air while maintaining contact with the culture medium, improving oxygenation, neuronal survival, and axonal outgrowth relative to submerged culture ~\cite{Giandomenico2019}. Full culture details, media, and slicing and differentiation (Fig. 1) procedures are provided in the "Supplementary Methods". In all recordings, stimulation was delivered through the array as a vertical line of electrodes (one column over a contiguous row range), and stimulator and recording shared the same hardware clock.

\begin{figure}[h]
\centering
\includegraphics[width=13cm, height=13cm]{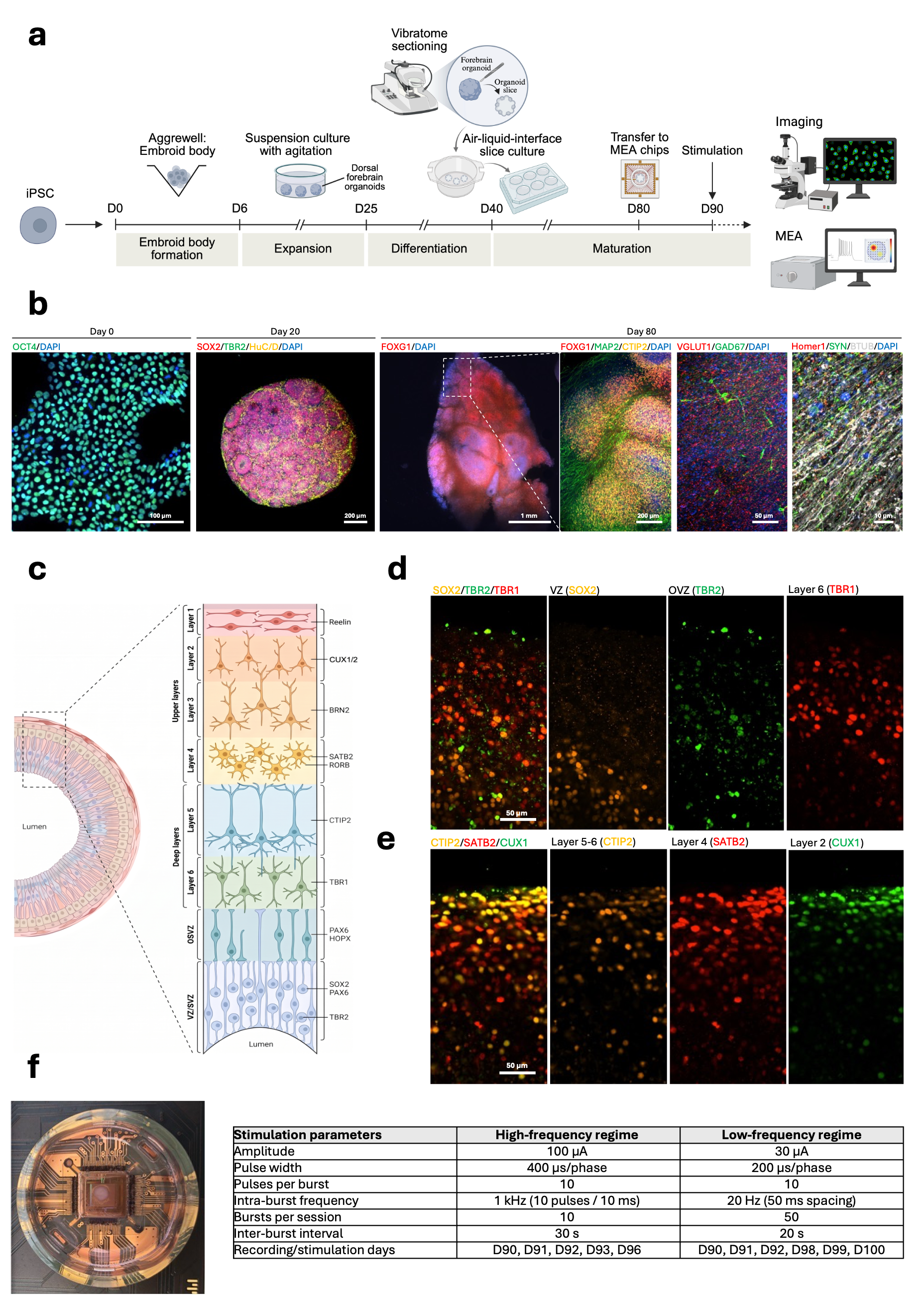}
\caption{Generation of air-liquid interface cortical organoids (ALIFOs) for multi-electrode array (MEA) stimulation. a. Experimental setup: Embryoid bodies were generated from induced pluripotent stem cells (iPSCs) and differentiated to dorsal forebrain organoids. Organoids were sectioned on a vibratome at day 40 and cultured at the air-liquid interface until day 80 where they were transferred to MEA chips. Stimulations and recordings were initiated at day 90. b. Representative immunocytochemistry (ICC) of iPSCs (day 0: OCT4 (green)), cortical organoids (day 20: SOX2 (red) / TBR1 (green) / HuC/D (yellow)) and ALIFOs (day 80: FOXG1 (red) / MAP2 (green) / CTIP2( yellow), VGLUT1( red) / GAD67 (green) and Homer1 (red) / SYN1 (green) / BTUB (grey)). Nuclei are stained with DAPI (blue). Scalebar size indicated on each image. c. Schematic representation of the cortical layers and key markers found in the developing human brain. d-e. Representative ICC for different layer markers expressed in the ALIFOs at day 80 showing D) SOX2(yellow)/TBR2(green)/TBR1(red) and E) CTIP2(yellow)/SATB2(red) /CUX1(green). Scalebar 50 um. f. Image of ALIFO plated on MEA chip at day 80 and stimulation parameters for the high- and low-frequency regime initiated at day 90.}
\end{figure}

\noindent The two stimulation regimes are specified in full in Table 1. Both delivered bursts of ten pulses, repeated at a fixed inter-burst interval, but differed principally in intra-burst frequency. The "high-frequency regime" delivered the ten pulses over 10 ms (1 kHz), whereas the "low-frequency regime" delivered them at 50 ms spacing (20 Hz). The regimes also differed in pulse amplitude, pulse width, number of bursts per session and inter-burst interval. We tabulate every one of these parameters explicitly, because a central finding of this work is that the evoked plasticity is sensitive to them, and therefore complete reporting of stimulation parameters is a prerequisite for cross-study comparison in organoid intelligence.

\begin{table}[htbp]
\centering
\caption{Stimulation regimes, organoids, and recording parameters.
Identifiers denote HD-MEA chips.}

\label{tab:regimes}
\renewcommand{\arraystretch}{1.25}
\footnotesize 
\begin{tabular}{lll}
\toprule
\textbf{Parameter} & \textbf{High-frequency regime} & \textbf{Low-frequency regime} \\
\midrule
Stimulated organoids        & 552, 613 ($n=2$)            & 556, 601, 611, 699, 617, 626 ($n=6$) \\
Stimulation-naive controls  & 612 (single-stim at D96)     & 602, 607, 620, 627 ($n=4$) \\
Developmental age (days)    & $\sim$90                & $\sim$90 \\
Pulse shape                 & Biphasic (symmetric)                   & Biphasic (symmetric) \\
Amplitude                   & 100 $\mu$A                  & 30 $\mu$A \\
Pulse width                 & 400 $\mu$s/phase            & 200 $\mu$s/phase \\
Pulses per burst            & 10                          & 10 \\
Intra-burst frequency       & 1 kHz (10 pulses / 10 ms) & 20 Hz (50 ms spacing) \\
Bursts per session          & 10                          & 50 \\
Inter-burst interval        & 30 s                        & 20 s \\
Recording duration          & $\sim$360 s                 & $\sim$1080 s \\
Recording days              & D90, D91, D92, D93, D96          & D90, D91, D92, D98, D99, D100 \\
\bottomrule
\end{tabular}
\end{table}

\subsection{Reframed evoked-response read-outs}
\label{sec:readouts}
Let the response window be $W_r=[0,200]$~ms and baseline $W_b=[-250,-50]$~ms (equal widths,
$|W_r|=|W_b|$). For trial $k$ and electrode $i$, let $R_{ik}$ and $B_{ik}$ be the evoked and
baseline spike counts. We define three independent per-trial read-outs ~\cite{Mazzucato2016}.

\paragraph{Magnitude.}
\begin{equation}
M_k \;=\; \sum_{i=1}^{N} R_{ik} \;-\; \frac{|W_r|}{|W_b|}\sum_{i=1}^{N} B_{ik}.
\label{eq:mag}
\end{equation}

\paragraph{Synchrony.} Let $\{\tau_m\}$ be the evoked spike times (relative to onset) in $W_r$
on trial $k$. With temporal dispersion $\varsigma_k=\mathrm{SD}(\{\tau_m\})$,
\begin{equation}
\mathcal{S}_k \;=\; \frac{1}{\varsigma_k},
\label{eq:sync}
\end{equation}
defined only when the window contains at least $50$ spikes (else undefined). In this context, smaller dispersion meant 
 higher synchrony.

\paragraph{Responsive electrodes (adaptive).} Electrode $i$ is responsive on a given day if its
evoked count reliably exceeds baseline across $K$ trials. With $d_{ik}=R_{ik}-B_{ik}$, mean
$\bar d_i$, SD $s_i$, the one-sided paired statistic is
\begin{equation}
t_i \;=\; \frac{\bar d_i}{s_i/\sqrt{K}},
\qquad
p_i = 1 - \mathcal{T}_{K-1}(t_i),
\label{eq:respt}
\end{equation}
with $\mathcal{T}_{K-1}$ the Student-$t$ CDF; $i$ is responsive if the Benjamini--Hochberg
FDR-adjusted $p_i < q$ ($q=0.05$) and $\bar d_i>0$ ~\cite{BenjaminiHochberg1995}. The responsive set is
$\mathcal{V}_{\mathrm{resp}}$, of size $n_{\mathrm{resp}}=|\mathcal{V}_{\mathrm{resp}}|$.

\paragraph{Within-session trend.} For a per-trial read-out $y_k$ ($k=1,\dots,K$), the
within-session trend is the Theil--Sen slope \cite{Sen1968}
\begin{equation}
\hat\beta = \operatorname{median}_{k<l}\frac{y_l - y_k}{\,l-k\,},
\label{eq:theilsen}
\end{equation}
with significance from Spearman's rank correlation between $y_k$ and $k$ (validly detected
trials only). Negative $\hat\beta$ for magnitude $M_k$ or synchrony $\mathcal{S}_k$ indicates within-session
depression / desynchronization.

\paragraph{Detrending and population coherence (PC1).} To remove the shared within-session
trend before assessing co-variation, each electrode's response series is linearly detrended, i.e., 
with design $\bm{u}=(1,2,\dots,K)^\top$ centered as $\tilde{\bm{u}}=\bm{u}-\bar u$, the residual
for electrode $i$ is
\begin{equation}
\tilde R_{ik} \;=\; R_{ik} - \Big(\bar R_i + \hat s_i\,\tilde u_k\Big),
\qquad
\hat s_i = \frac{\sum_k \tilde u_k\,(R_{ik}-\bar R_i)}{\sum_k \tilde u_k^2}.
\label{eq:detrend}
\end{equation}
Population coherence is the fraction of variance on the first principal component of the
detrended responsive-population matrix $\tilde{\bm{R}}\in\R^{K\times n_{\mathrm{resp}}}$:
\begin{equation}
\mathrm{PC1} \;=\; \frac{\lambda_1}{\sum_{m}\lambda_m},
\qquad \lambda_m = \mathrm{eig}_m\!\Big(\tfrac{1}{n_{\mathrm{resp}}}\,\tilde{\bm{R}}\,\tilde{\bm{R}}^\top\Big).
\label{eq:pc1}
\end{equation}
Computing PC1 on detrended data ensures it reflects genuine shared trial-to-trial variability
rather than the shared depression trend. PC1 is a stable, low-trial-count substitute for an
edge-level connectivity graph.

\paragraph{Spatial extent.} For responsive positions presented by rows and columns  $\{(r_i,c_i)\}_{i\in\mathcal{V}_{\mathrm{resp}}}$,
the spatial spread is
\begin{equation}
\Sigma \;=\; \sqrt{\,\mathrm{Var}(r_i) + \mathrm{Var}(c_i)\,}.
\label{eq:spread}
\end{equation}

\subsection{Statistical and interpretive notes}
In this study, the high-frequency regime consisted of two repeatedly-stimulated organoids and one single-stimulation control. The low-frequency regime consisted of six repeatedly-stimulated organoids and four stimulation-naive controls. Findings within each regime are reported as reproducible, control-supported observations rather than population-level statistics, and the central comparison is between regimes. Across-day
comparisons report both the first-trial (``fresh'') response and the session mean. Per-day
pairwise connectivity (edge) graphs were constructed and evaluated, but are not a primary result
because at $K=10$ trials, the pairwise correlation estimates were not reliably thresholdable. Supplementary preprocessing included band-pass $300$--$6000$~Hz;
stimulus-artifact blanking; threshold detection at $5\times$ baseline noise SD and optional spike
sorting with curation.

\section{Results}

\subsection{In both regimes: The evoked response is a near-synchronous network burst, not a propagating wave}
\label{sec:prop}
In both stimulation regimes, each burst reliably evoked a large population response. Stimulus onsets recovered from the population-rate trace formed a regular train at the programmed inter-burst interval, confirming reliable locking once acquisition timing was corrected. At millisecond resolution, the evoked response peaked within tens of milliseconds of onset.

\begin{figure}[h]
\includegraphics[width=8.4cm, height=6cm]{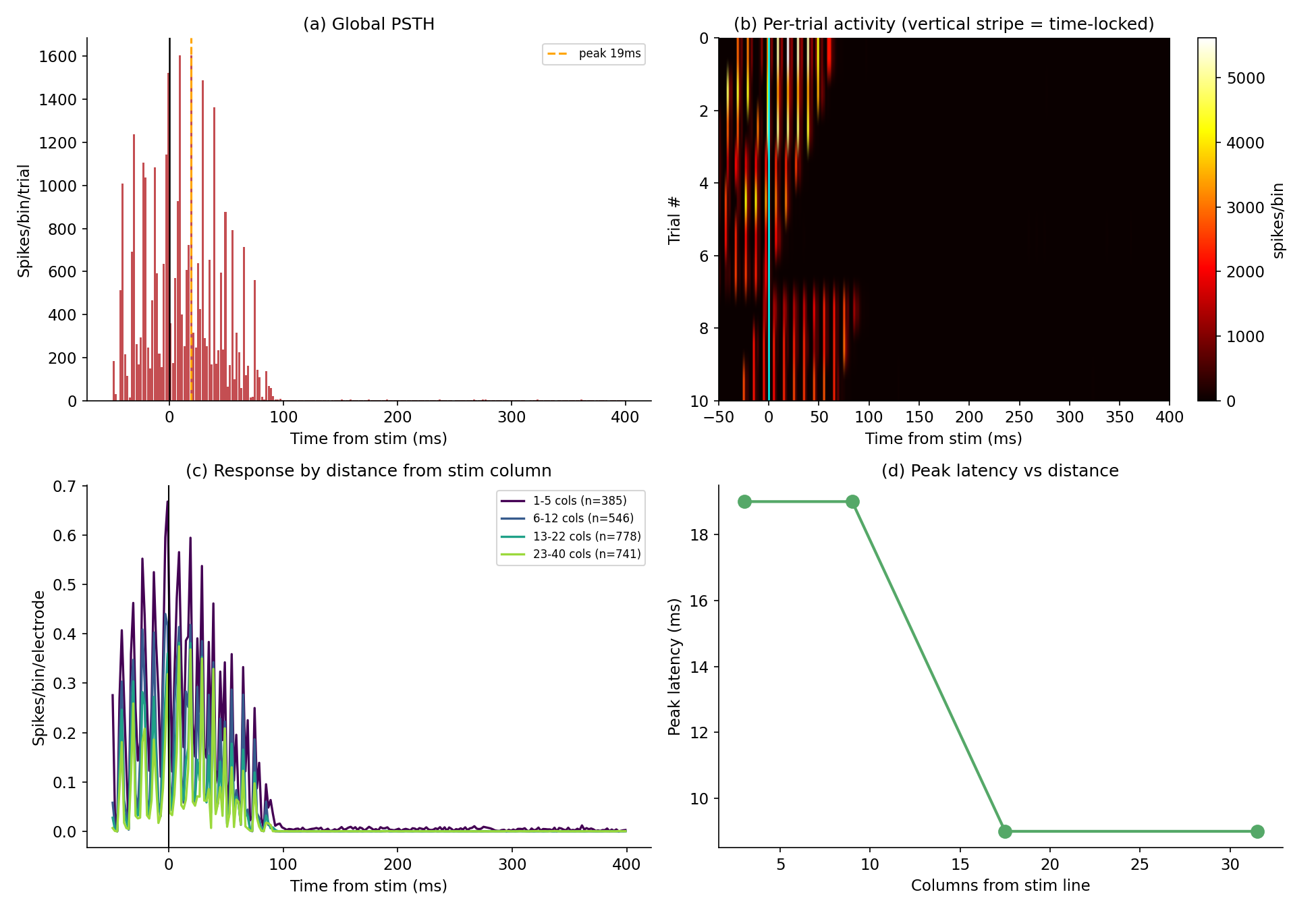}
\includegraphics[width=8.4cm, height=6cm]{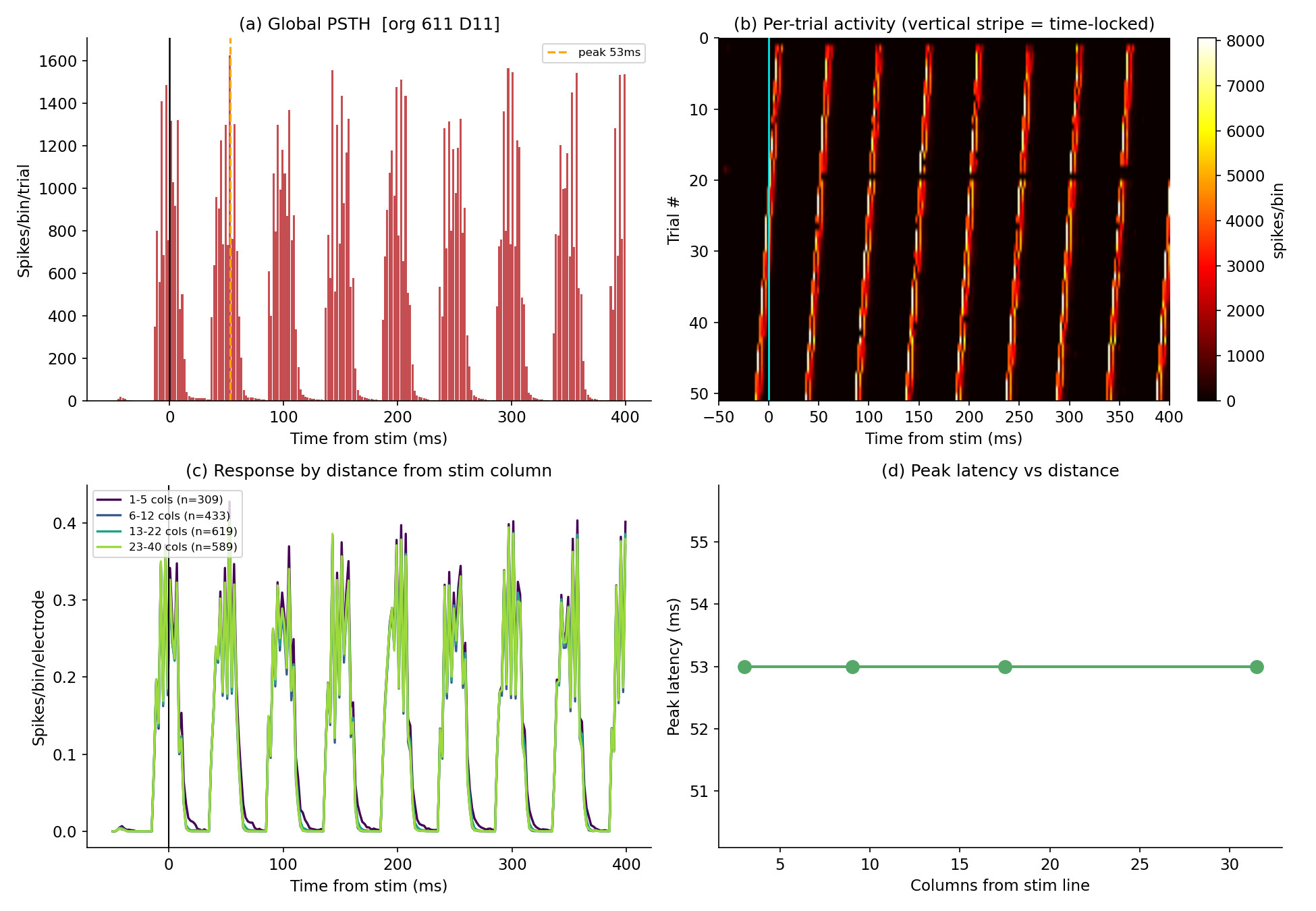}
\caption{Evoked-response timing in the two regimes. Left block: high-frequency regime (organoid 552); right block: low-frequency regime (organoid 611, D11). Stimulation bursts, global peri-stimulus time histogram (PSTH), and peak latency vs. distance. In Figure 2d, the y-axis spans only the observed ~10 ms range, which visually amplifies what is, in absolute terms, a negligible latency variation.}
\end{figure}

\noindent Testing the central premise of the graph-computational framework (Theorem 1, Supplementary Methods), we grouped responses by distance from the stimulation line and measured the peak-latency-versus-distance relationship. As shown in Fig. 2, in both regimes, peak latency varied by only 10 ms across the full array and showed no monotonic increase with distance from the stimulation line (fitted slopes $\approx 0$~ms per electrode-column, and if anything slightly negative). For comparison, a wave propagating through the tissue would produce latencies increasing by tens to hundreds of milliseconds with distance. The near-constant, non-monotonic latency profile therefore indicates that distal and proximal electrodes were recruited essentially simultaneously, which is a near-synchronous, network-wide burst rather than an outward-propagating wave. The evoked response is therefore a fast, near-synchronous, network-wide burst rather than an outward-propagating wave that was held across the two regimes despite their differences in intra-burst frequency and amplitude. Consequently $\dmax$
(equation (11), Supplementary Methods) does not index a real spreading process, and $\mathrm{EIC}$
(equation (9), Supplementary Methods), $\mathrm{RI}$ (equation (10), Supplementary Methods), and $\Deff\ge\dmax$ (equation (11), Supplementary Methods) are not applicable to these recordings.

\noindent This invariance is consistent with the dense recurrent connectivity of three-dimensional cultures, which promotes rapid global synchronization once activity crosses threshold anywhere in the network. Notably, in both high-frequency and low-frequency cohort, robust evoked responses were present at 90 days, an age preceding the spontaneous emergence of synchronized network activity typically reported in these organoids (100–120 days). This indicates that direct stimulation elicits network-wide responsiveness before the network self-organizes to generate such activity autonomously, and that this response mode is not a transient feature of early development but persists throughout maturation.

\subsection{In either regime: the propagation and connectivity metrics are not estimable}
\label{sec:prop2}

As the evoked response does not propagate, the propagation-dependent metrics do not apply in either regime. We additionally constructed the per-burst functional connectivity graphs and evaluated their co-variation structure, but the edge estimates were not reliably thresholdable. In the high-frequency regime, this reflected the low burst count (K = 10), where the null distribution of pairwise correlations is broad (permutation thresholds approaching |r| = 0.98) and alternative detrending choices disagreed substantially on derived measures. In the low-frequency regime, despite the larger burst count (50), the near-synchronous, network-wide response rendered pairwise correlations near-degenerate, i.e., electrodes co-activate almost simultaneously on every burst, and as a result, edge-level structure again could not be reliably resolved. In both regimes, therefore, network-level conclusions rest on the responsive-population size and detrended coherence rather than on edge-level graph statistics. We therefore base all network-level conclusions on the robust, low-trial-count read-outs and responsive-population size (equation \eqref{eq:respt}) and detrended population coherence PC1 (equation \eqref{eq:pc1}), rather than on edge-level graph statistics. The status of each originally-proposed metric is summarized in Section~\ref{sec:graph-metric}.

\subsection{The direction of stimulation-induced plasticity is regime-dependent}
\label{sec:acrossday}

Against the invariant near-synchronous response, the direction of change induced by repeated stimulation differed sharply between the two regimes (opposite signs).

\noindent \textbf{High-frequency regime: \textit{"depression"}}. Under the ~1 kHz burst regime, repeated stimulation progressively depressed the evoked response. Within a session, the net evoked magnitude (equation \eqref{eq:mag}) declined across the ten bursts, with significant negative within-session slopes (equation \eqref{eq:theilsen}) in the majority of recordings. This was most consistently observed in organoid 613 and in the single-stimulation control 612, which showed the steepest within-session decline despite no prior stimulation history. Across days, the session-averaged response fell markedly by day 7 of stimulation (Fig. 3, Table 2), and the reliably-responding electrode population contracted from essentially the whole array to 10\% by day 7 of stimulation in both repeatedly-stimulated organoids (552: 3852→384; 613: 1711→486), while the developmentally-matched, stimulation-nave control 612 responded on 93\% of the array at the same age.

\begin{table}[htbp]
\centering
\footnotesize 
\caption{Responsive-electrode count and array fraction across days in high-frequency regime. D1 of stimulation corresponds to D90 of developmental age.}
\label{tab:responsive_hf}
\renewcommand{\arraystretch}{1.25}
\begin{tabular}{lccccc}
\toprule
\textbf{Organoid} & \textbf{D1} & \textbf{D2} & \textbf{D3} & \textbf{D4} & \textbf{D7} \\
\midrule
552 responsive        & 3852 & 4020 & 4037 & 4005 & \textbf{384} \\
\quad(\% array)       & 94\% & 99\% & 99\% & 99\% & \textbf{9.5\%} \\
613 responsive        & 1711 & 2932 & 574  & 4048 & \textbf{486} \\
\quad(\% array)       & 42\% & 72\% & 14\% & 100\% & \textbf{12\%} \\
612 control responsive & ---  & ---  & ---  & ---  & \textbf{3788} \\
\quad(\% array)       & ---  & ---  & ---  & ---  & \textbf{93\%} \\
\bottomrule
\end{tabular}
\end{table}

\noindent \textbf{Low-frequency regime: \textit{"facilitation"}}. Under the 20 Hz burst regime, the same measures moved in the opposite direction (Fig. 3). The net evoked magnitude increased across bursts within a session, where within-session slopes were positive in every one of the 36 recordings, and significantly so (p < 0.05) in 21 of them. It is worth highlighting that not a single recording showed significant within-session depression. The first-burst response was consistently weaker than the session mean (first-to-mean ratio < 1 across recordings), the signature of a response that builds rather than runs down. Across days, the reliably-responding population remained near-complete throughout (typically >95\% of the array on every day, in every organoid), with no contraction of the kind seen in the high-frequency regime.

\begin{figure}[h]
\centering
\includegraphics[width=10cm, height=4cm]{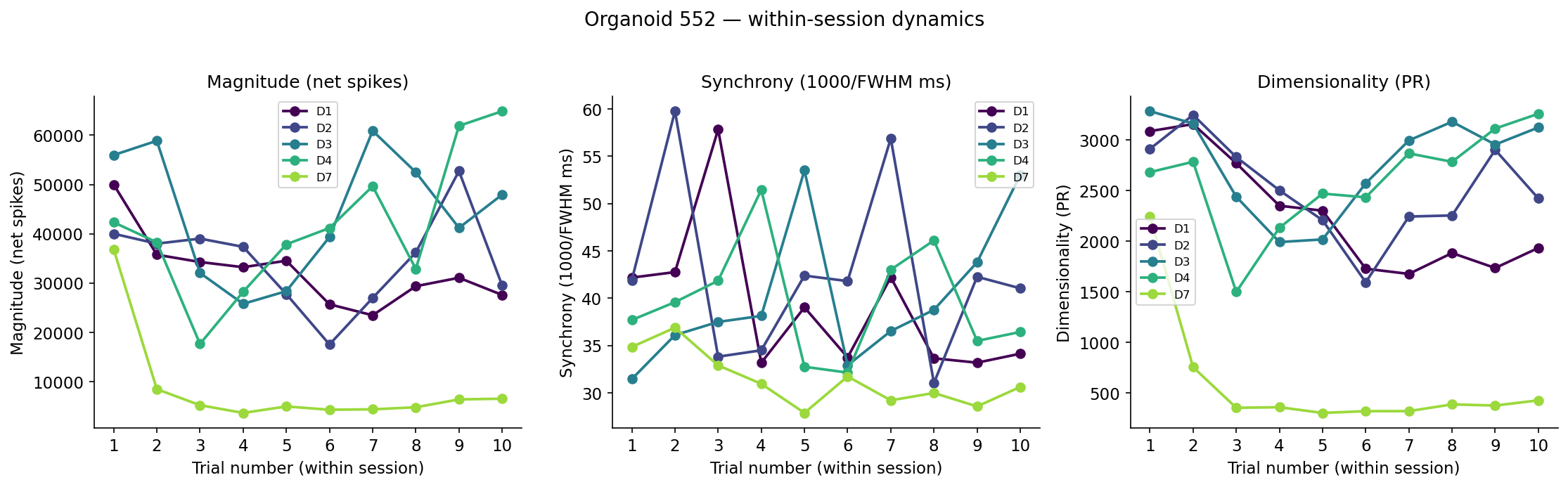}
\includegraphics[width=10cm, height=4cm]{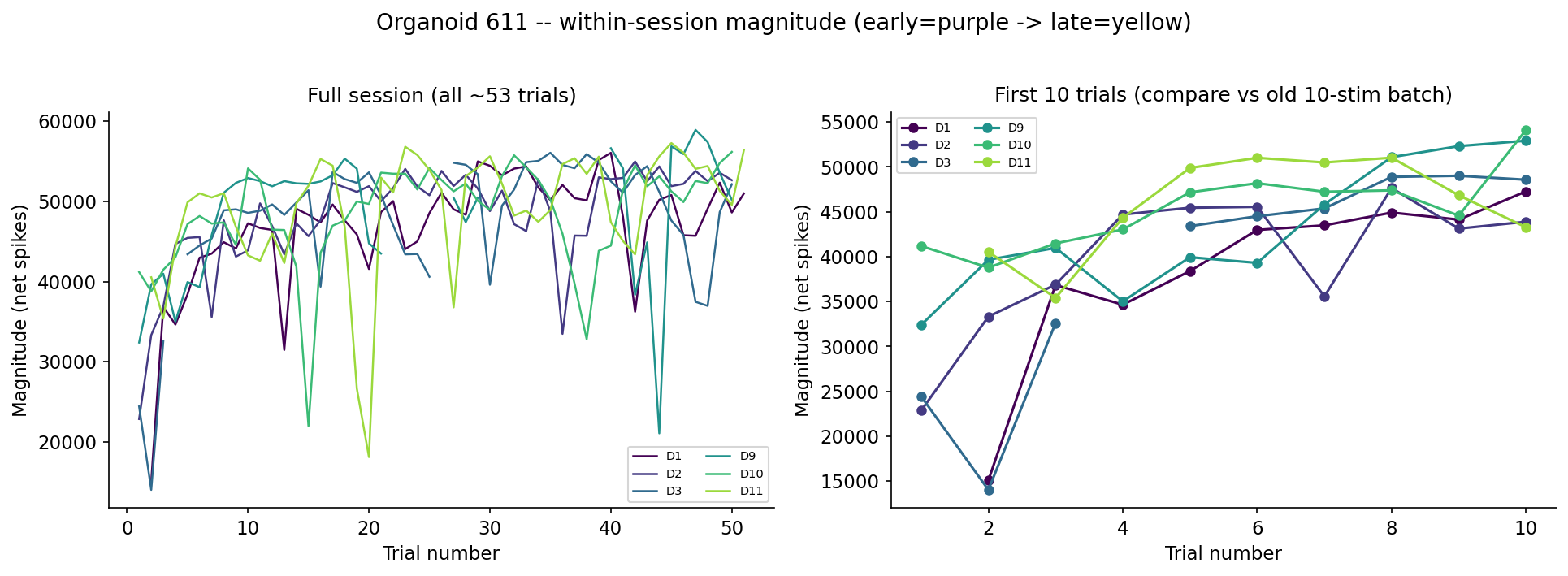}
\caption{Within-session dynamics contrast. Top: high-frequency regime (organoid 552), magnitude, synchrony, and dimensionality across the ten bursts of each session, the response declines within sessions. Bottom: low-frequency regime (organoid 611), within-session magnitude over the full session (left) and the first ten bursts (right), the response builds. The two regimes show opposite within-session slopes under identical analysis.}
\end{figure}

\subsection{The sign reversal is not an artifact of the number of stimuli}
\label{sec:signrev}

The two regimes delivered different numbers of bursts per session (10 in the high-frequency regime vs 50 in the low-frequency regime), raising the possibility that the opposite plasticity signs reflect stimulus count rather than regime. To exclude this, we recomputed the within-session magnitude slope for the low-frequency recordings using only their first ten bursts, matching the high-frequency burst number exactly, and compared the sign of the slope in this matched window against the full session (Fig. 4).

\begin{figure}[h]
\centering
\includegraphics[width=6cm, height=5cm]{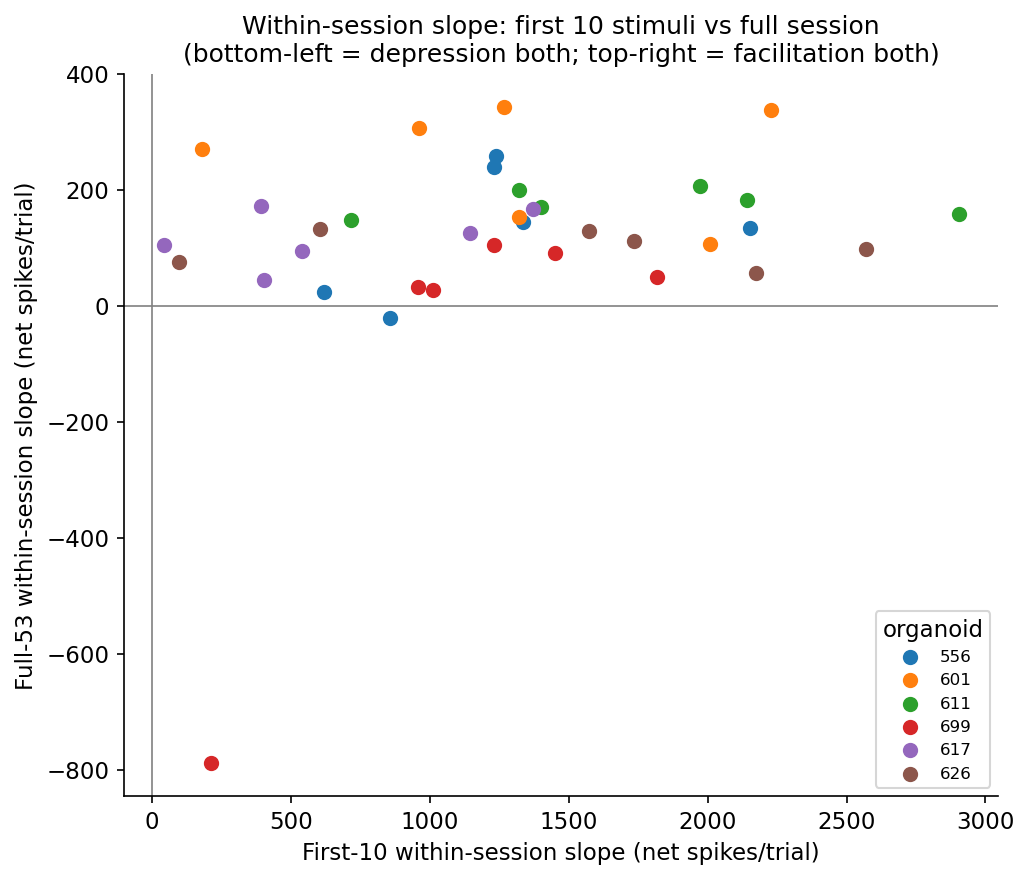}
\caption{Within-session magnitude slope computed over the first ten bursts (x-axis) versus the full session (y-axis), for the 36 low-frequency recordings. All recordings fall in the positive (facilitating) range on both axes; none shows depression. Restricting to the first ten bursts, matching the high-frequency burst count does not recover depression, confirming the sign reversal is not an artifact of stimulus number.}
\end{figure}

\noindent Restricting to the first ten bursts did not recover depression. All 36 low-frequency recordings retained positive (facilitating) first-ten slopes, 21 of them significantly so (p < 0.05), and none showed significant depression over the first ten bursts (Fig. 4). The facilitation signature was consistent in both the full session and the matched window. Across the low-frequency recordings, the first-burst response was weaker than the session mean, with a first-to-mean ratio of 0.5–0.95 (typically 0.7–0.9), the hallmark of a response that builds across stimuli. The high-frequency recordings showed a first-to-mean ratio consistently above unity (1.1–1.8, including the single-stimulation control 612 at 1.8), indicating a response that starts strong and runs down.

\subsection{High-frequency depression structure: preserved capacity, degraded endurance, and spatial contraction}
\label{sec:capacity}

The high-frequency depression (Section~\ref{sec:acrossday}) had a specific structure that distinguishes a loss of endurance from a loss of capacity. Separating the first-burst ("fresh") response from the session mean showed the two behaving very differently across days. First-burst magnitude was relatively preserved from day 1 of stimulation (D90 of developmental age) to day 7 (552: 50,000 → 37,000 net spikes; 613: 46,000 → 42,000), whereas the session mean collapsed (552: 32,000 → 8,500; 613: 15,000 → 10,500), so that the first-to-mean ratio grew from 1.5–3× early to 6× by day 7. The network's capacity to mount a strong initial daily response was largely retained, while the ability to sustain responding across the session was degraded. The stimulation-naive control 612 was consistent with this, as at day 7, it produced both the highest first-burst response (73,500) and a high session mean.

\noindent At the network level, the reliably-responding electrode population (equation \eqref{eq:respt}) showed the clearest effect (Table 2). In both repeatedly-stimulated organoids, it collapsed from essentially the whole array to 10\% by day 7, whereas the developmentally-matched, single-stimulation control 612 responded on 93\% of the array at the same age, an order-of-magnitude difference attributable to stimulation history rather than to maturation, viability or time on the array. The surviving day-7 responders in 552 were also spatially contracted (spatial spread $\Sigma$ from 26 to 10, equation \eqref{eq:spread}, indicating contraction towards a smaller region rather than uniform thinning (Fig. 5).

\noindent Crucially, this contraction was in population size and not in coherence. The detrended population coherence PC1 (equation \eqref{eq:pc1}) remained 0.4–0.6 across all conditions, including the small day-7 networks. Repeated high-frequency stimulation therefore removed electrodes from the responding pool rather than desynchronizing those that remained, implying that the effect was on how many units participated, and not on how coherently they fired.

\begin{figure}[h]
\centering
\includegraphics[width=8cm, height=4cm]{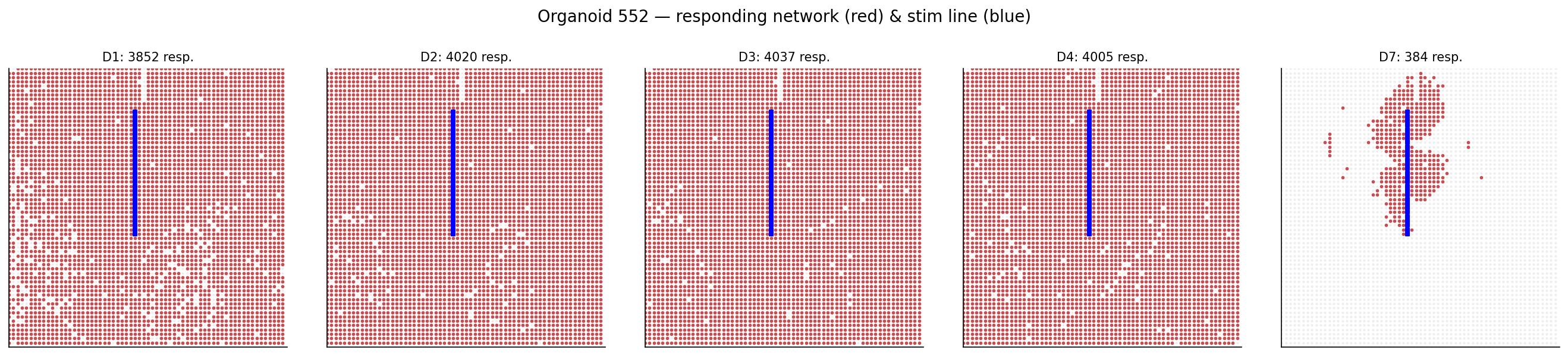}
\includegraphics[width=8cm, height=4cm]{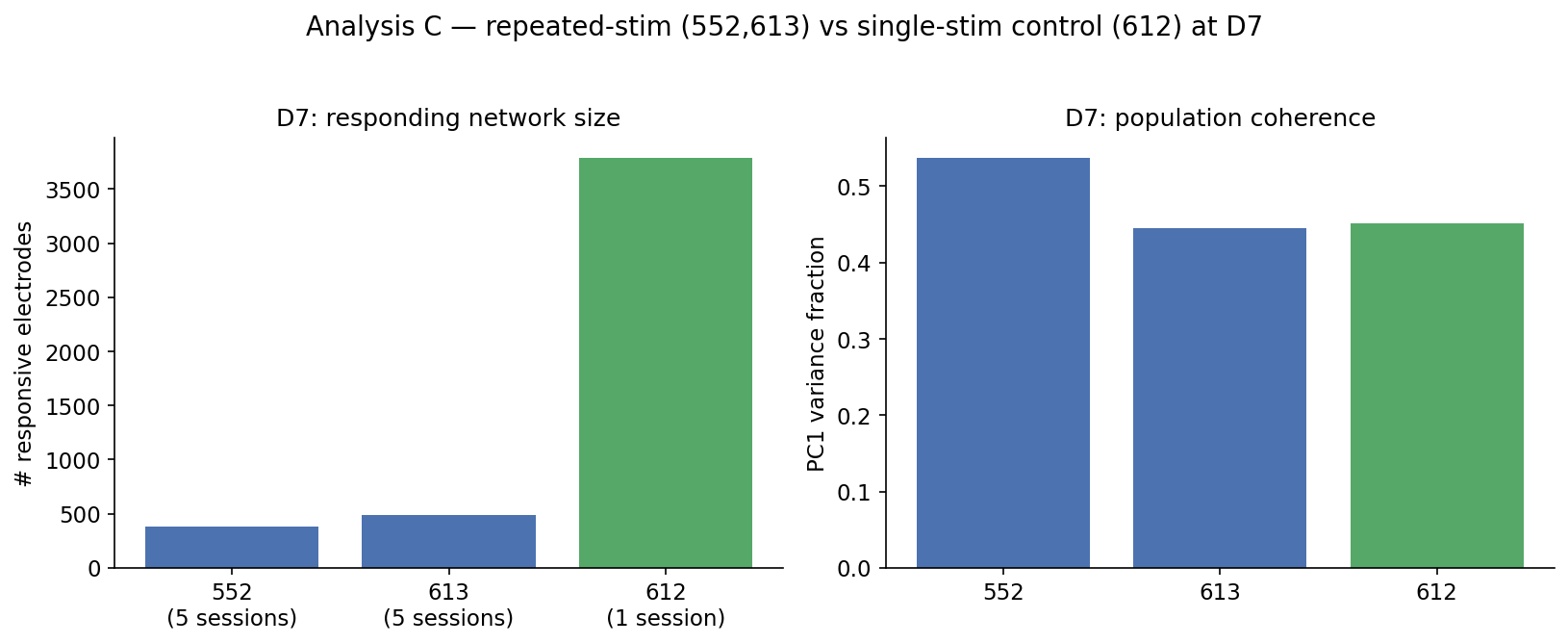}
\includegraphics[width=8cm, height=4cm]{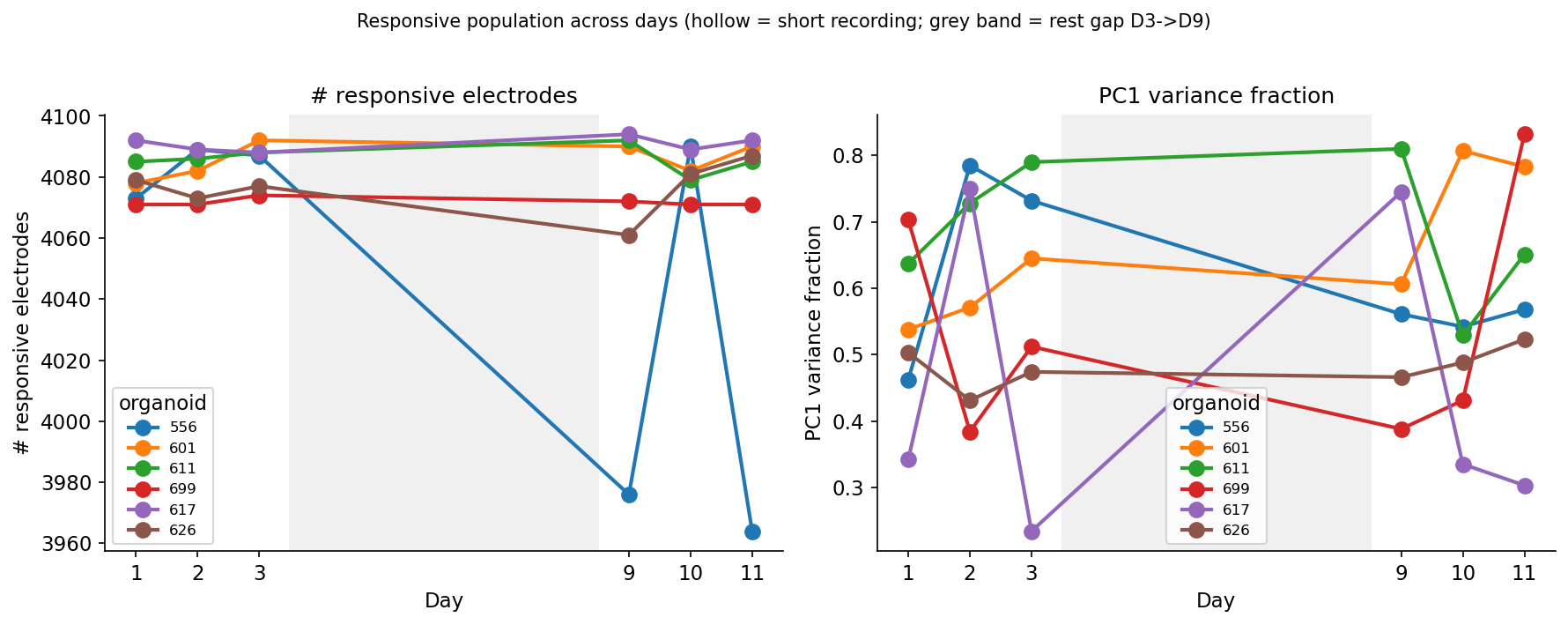}
\caption{Top (high-frequency regime): spatial maps of the responding network (red) and stimulation line (blue) across days for organoid 552 (top left), and the day-7 comparison of responding-network size and PC1 coherence for 552, 613, and the single-stimulation control (612). The responding population collapses across days in the repeatedly-stimulated organoids but is retained by the control. Bottom (low-frequency regime): Number of responsive electrodes and PC1 variance fraction. Day 1 (stimulation) corresponds to D90 of developmental age.}
\end{figure}

\begin{figure}[h]
\centering
\includegraphics[width=10cm, height=4cm]{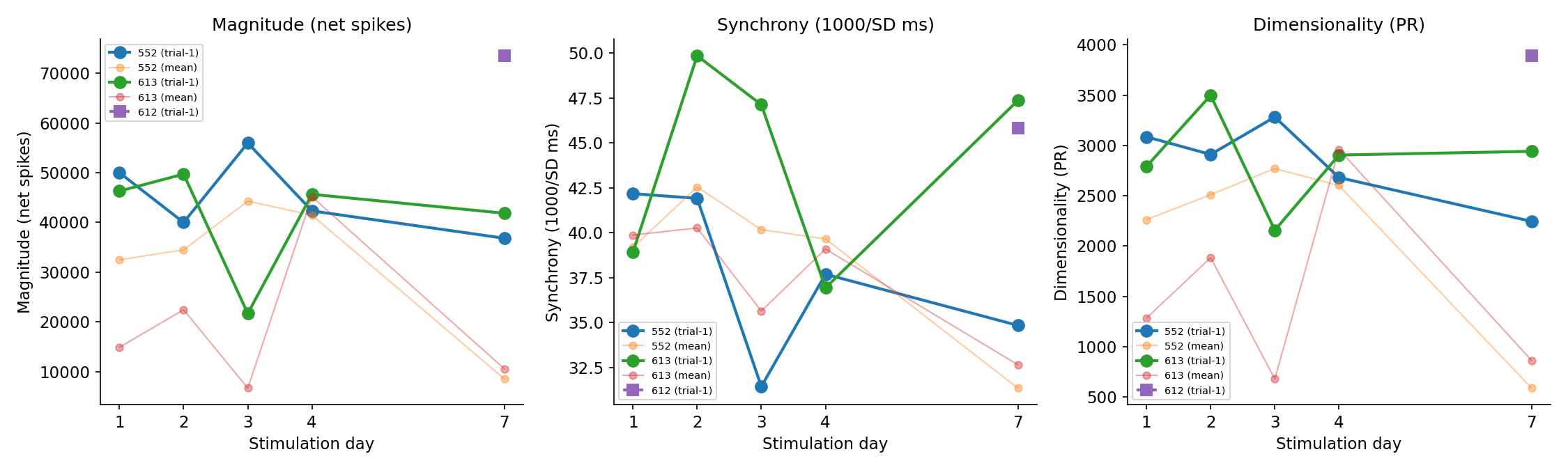}
\caption{High-frequency regime: magnitude, synchrony, and dimensionality across days, showing first-burst ("trial-1") and session-mean values for organoids 552 and 613 and the single-stimulation control (612). First-burst magnitude is largely preserved while the session mean collapses. Day 1 (stimulation) corresponds to D90 of developmental age.}
\end{figure}

\noindent Within sessions, the magnitude decline was accompanied by an independent change in temporal precision. 4 of 11 recordings showed significant desynchronization (evoked burst became progressively less synchronous across bursts (equation \eqref{eq:sync}) and none showed significant resynchronization, with 9 of 11 slopes negative overall. The significant desynchronization occurred in the repeatedly-stimulated, depressing organoids (552 and 613), while the single-stimulation control did not desynchronize. Desynchronization did not always track the magnitude decline (Fig. 6).

\subsection{Low-frequency facilitation structure: a maintained, non-contracting network}
\label{sec:lowfreq}

The low-frequency regime produced the mirror image of the high-frequency structure (Section~\ref{sec:capacity}). The first-burst magnitude was consistently below the session mean (first-to-mean 0.5–0.95; Section~\ref{sec:signrev}), and within-session magnitude slopes were positive in all 36 recordings. This facilitation was present from the earliest session and did not systematically steepen or reverse across days (Fig. 7).

\begin{figure}[h]
\centering
\includegraphics[width=10cm, height=4cm]{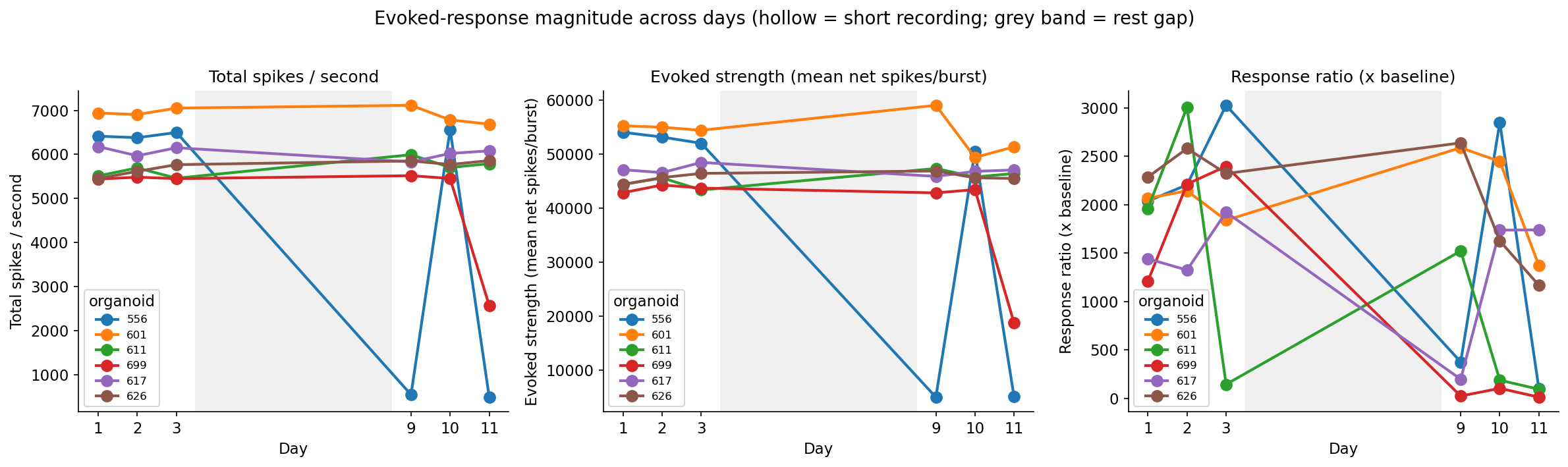}
\caption{Low-frequency regime: evoked-response magnitude across days for all six stimulated organoids. Total spikes per second, evoked strength (mean net spikes per burst), and response ratio (× baseline). Hollow markers denote short recordings excluded from trends; the grey band marks the D3–D9 rest gap. Magnitude is maintained or grows across days, with no across-day decline. Day 1 (stimulation) corresponds to D90 of developmental age.}
\end{figure}

\noindent At the network level, the responding electrode population showed no contraction of the kind that defined the high-frequency regime. Across all six organoids and all six recording days, the reliably-responding population remained at or near 100\% of the active array on every day, including in the late block (days 9–11 of stimulation). The detrended population coherence PC1 remained in a comparable range to the high-frequency regime (0.4–0.6), indicating that the maintained facilitation was not accompanied by a change in how coherently the population fired. Additionally, the synchronization pattern was balanced rather than directional. Of 36 recordings, 8 desynchronized and 7 resynchronized significantly, with no net trend. The responding network thus stayed both large and coherent throughout repeated low-frequency stimulation.

\subsection{Status of the graph-computational metric suite}
\label{sec:graph-metric}

The evoked response was near-synchronous and non-propagating in both regimes (Section~\ref{sec:prop}), and the per-burst connectivity graphs were not reliably estimable at the available trial counts for distinct reasons in the two regimes (low burst count in the high-frequency regime; near-synchronous co-activation in the low-frequency regime) (Section~\ref{sec:prop2}). The propagation and connectivity-dependent metrics of the framework are therefore not applicable to these preparations. This is now supported across two stimulation regimes, rather than a single dataset. The two metrics that do not depend on measurable propagation (the participation-ratio dimensionality and, in repurposed form, the reconfiguration index) were retained and applied to both regimes. Table 3 summarizes the status of each originally-proposed metric under the empirical findings.

\begin{table}[htbp]
\centering
\footnotesize 
\caption{Status of each originally-proposed graph-computational metric under the
empirical findings.}
\label{tab:metric_status}
\renewcommand{\arraystretch}{1.3}
\begin{tabular}{p{3.1cm} p{4.4cm} p{6.0cm}}
\toprule
\textbf{Metric} & \textbf{Original role} & \textbf{Status in this study} \\
\midrule
BMP test ($D_{\text{eff}} \ge d_{\max}$), equation (2) & Link propagation depth to integration & Set aside --- no propagation (slope $\approx 0$), both regimes \\
EIC $= D_{\text{eff}}$, equation (11) & Multi-hop integration depth & Not applicable --- synchronous burst, both regimes \\
RI, equation (12) & Fraction of network reached & Not informative --- near-global, no propagation structure \\
SSI, equation (14) & Stimulus-specific encoding & Not estimated --- a single stimulation condition per organoid \\
PR, equation (15) & Effective \# activity modes & Retained --- per-trial read-out and PC1 coherence, both regimes \\
CRI, equation (16) & Plasticity across epochs & Retained --- across-day / across-session change in valid read-outs \\
\bottomrule
\end{tabular}
\end{table}

\section{Discussion}
\label{disc}

We set out to characterize stimulus-evoked network dynamics in human cortical organoids and to test how those dynamics depend on the stimulation regime, using a graph computational framework and a longitudinal two-regime design. Three results structure our findings. First, the evoked response is a fast, near-synchronous, network-wide burst with no measurable outward propagation, which was invariant across two stimulation regimes. Second, against this invariant backdrop, the direction of stimulation-induced plasticity was regime-dependent. Repeated high-frequency burst stimulation progressively depressed and spatially contracted the evoked response, whereas repeated low-frequency burst stimulation facilitated it. Third, because the property that reverses sign (the direction of evoked plasticity), is precisely the property on which organoid-intelligence applications depend, its sensitivity to stimulation parameters carries a direct lesson for the reproducibility of that field. We discuss the invariant and variable findings in turn, their mechanistic and biological interpretation, and their implications for computing with organoids. For clarity, given the range of measures examined, Table~\ref{tab:headtohead} consolidates the full comparison between the two regimes across every level of analysis, distinguishing the features that were invariant from those whose sign reversed.

{\renewcommand{\arraystretch}{1.2}%
\scriptsize
\setlength{\tabcolsep}{3.5pt}
\begin{longtable}{>{\raggedright\arraybackslash}p{2.75cm}
                  >{\raggedright\arraybackslash}p{4.35cm}
                  >{\raggedright\arraybackslash}p{4.35cm}
                  >{\centering\arraybackslash}p{1.15cm}}
\caption{Head-to-head comparison of the high-frequency (1\,kHz)
and low-frequency (20\,Hz) stimulation regimes across all levels of analysis.
Green (INV.) marks features that were invariant across regimes; red (OPP.) marks
features whose sign or direction reversed between regimes. Chip identifiers are
used throughout.}
\label{tab:headtohead}\\
\toprule
\rowcolor{hdr}
\textcolor{white}{\textbf{Metric}} &
\textcolor{white}{\textbf{High-freq (1\,kHz)}} &
\textcolor{white}{\textbf{Low-freq (20\,Hz)}} &
\textcolor{white}{\textbf{Verdict}} \\
\midrule
\endfirsthead
\multicolumn{4}{l}{\footnotesize\emph{Table \ref{tab:headtohead} (continued)}}\\
\toprule
\rowcolor{hdr}
\textcolor{white}{\textbf{Metric}} &
\textcolor{white}{\textbf{High-freq (1\,kHz)}} &
\textcolor{white}{\textbf{Low-freq (20\,Hz)}} &
\textcolor{white}{\textbf{Verdict}} \\
\midrule
\endhead
\bottomrule
\endfoot
 
\multicolumn{4}{l}{\cellcolor{blockbg}\textbf{1. Invariant findings}} \\
Evoked response mode & Near-synchronous burst & Near-synchronous burst & \INV \\
Peak-latency vs distance & Slope $\approx 0$ (no propagation) & Slope $\approx 0$ (no propagation) & \INV \\
Propagation metrics (EIC, RI, $d_{\max}$) & Not applicable & Not applicable & \INV \\
Edge connectivity estimable? & No ($K{=}10$, thr $\approx 0.98$) & No (synchrony degeneracy) & \INV \\
PC1 population coherence & 0.4--0.6 & 0.4--0.6 & \INV \\
\midrule
\multicolumn{4}{l}{\cellcolor{blockbg}\textbf{2. Within-session (across bursts / trials)}} \\
Magnitude slope & Significant \textbf{negative} (majority) & \textbf{Positive} 36/36; 21 sig.; 0 depression & \OPP \\
Direction of plasticity & \textbf{Depression} & \textbf{Facilitation} & \OPP \\
First-to-mean ratio & $>1$ always (1.16--4.3) & Mostly $<1$ (starts weak, builds) & \OPP \\
First-10-burst matched test & Depresses over first 10 & Facilitates over first 10 (36/36) & \OPP \\
Synchrony trend & Directional desync: 4/11 desync, 0 resync & Balanced: 8/36 desync, 7/36 resync & \OPP \\
Desync tied to depression? & Yes (552/613); control does NOT & No net direction & --- \\
\midrule
\multicolumn{4}{l}{\cellcolor{blockbg}\textbf{3. Across-day / across-session dynamics}} \\
Session-mean magnitude & \textbf{Collapses} by D7 & Maintained / flat & \OPP \\
First-burst (``fresh'') magnitude & Largely \textbf{preserved} across days & Maintained & Similar \\
Capacity vs endurance & Capacity spared, \textbf{endurance degraded} & Both maintained & HF-only \\
Recovery between sessions & Yes (fresh response returns) & N/A (no depletion) & --- \\
\midrule
\multicolumn{4}{l}{\cellcolor{blockbg}\textbf{4. Network-level (spatial)}} \\
Responsive population (late) & \textbf{Collapses} 10\% (552:384; 613:486) & Maintained 100\%, all organoids & \OPP \\
Control at matched age & 612: \textbf{93\%} (3788 electrodes) & Controls: stable baseline & --- \\
Spatial spread $\Sigma$ & \textbf{Contracts} (26 $\to$ 10) & No contraction & \OPP \\
Effect expressed as & Population \textbf{size}, not coherence & Maintained size + coherence & --- \\
\midrule
\multicolumn{4}{l}{\cellcolor{blockbg}\textbf{5. Metric-suite verdict (both regimes)}} \\
BMP test ($D_{\text{eff}}\!\ge\!d_{\max}$) & \multicolumn{2}{l}{Set aside --- no propagation} & \INV \\
EIC $=D_{\text{eff}}$ & \multicolumn{2}{l}{Not applicable --- synchronous burst} & \INV \\
RI & \multicolumn{2}{l}{Not informative --- near-global} & \INV \\
SSI & \multicolumn{2}{l}{Not estimated --- single stim condition/organoid} & \INV \\
PR (dimensionality) & \multicolumn{2}{l}{Retained --- per-trial \& PC1} & \INV \\
CRI & \multicolumn{2}{l}{Retained --- across-day/session change} & \INV \\
\midrule
\multicolumn{4}{l}{\cellcolor{blockbg}\textbf{6. Bottom line}} \\
One-word summary & \textbf{Depression + contraction} & \textbf{Facilitation + maintenance} & \OPP \\
What stays the same & \multicolumn{2}{l}{Near-synchronous, non-propagating response} & \INV \\
What flips & \multicolumn{2}{l}{Sign of plasticity (magnitude, population, synchrony)} & \OPP \\
Lesson & \multicolumn{3}{p{11cm}}{Plasticity sign is set by the stimulation regime, not fixed by the tissue} \\
\end{longtable}
}

\subsection{What is invariant, and why}

The absence of a latency–distance gradient (peak-latency slope $\approx0$ in both regimes) indicates that focal stimulation recruits the network essentially simultaneously rather than through sequential, distance-dependent spread. Once activity crosses threshold anywhere in a densely recurrent network, it engages the whole connected population within tens of milliseconds, so the observable is the presence, size, and timing precision of a global burst rather than a travelling wavefront. This is consistent with the dense recurrent excitatory connectivity of three-dimensional cultures \cite{Trujillo2019}, and with the developmental and cellular state of the tissue. Single-nucleus transcriptomic profiling of age-matched ALI-FOs indicates that inhibitory (GABAergic) neurons constitute approximately 8\% of the neuronal population at the younger stage, below the 15–20\% typical of postnatal frontal cortex \cite{Bogetofte2026}. The inhibitory fraction of the low-frequency-regime cohort was not measured. 

\noindent This invariance carries a methodological corollary that generalizes beyond our preparations. Graph metrics premised on measurable multi-hop propagation, such as reachability, integration depth, and any lower bound of the $\Deff \ge \dmax$ form are only meaningful when the evoked response actually exhibits distance-dependent latency structure. We recommend that such structure be verified empirically before propagation-based graph metrics are applied to organoid or culture data; otherwise these metrics quantify a process the tissue does not exhibit. The fact that per-burst connectivity graphs were additionally not reliably estimable reinforces the same point. The robust, aggregate read-outs of the evoked response are a firmer basis than edge-level graph structure for these data.

\subsection{What is variable: frequency-dependent bidirectional plasticity}

Against this invariant response mode, repeated stimulation drove the evoked response in opposite directions under the two regimes. A stimulus-count-matched analysis confirmed that the sign reversal is not an artifact of the number of stimuli delivered.

\noindent The direction of this dependence is mechanistically interpretable. Near-tetanic, 1 kHz burst drive is expected to deplete releasable synaptic resources and engage short-term depression, whereas 20 Hz stimulation lies within the frequency range associated with the induction of potentiation. The two regimes thus moved the evoked response in directions broadly consistent with their stimulation frequencies. What matters for the interpretation of organoid experiments is the magnitude of the consequence. A change in stimulation regime did not merely scale the response up or down, it reversed the sign of the plasticity the network expressed, from progressive depression and network contraction to facilitation and a maintained network.

\noindent We emphasize that our two regimes differed in more than intra-burst frequency, as they also differed in pulse amplitude (100 versus 30 µA) and pulse width (400 versus 200 µs/phase). We therefore do not isolate frequency as the sole cause of the sign reversal. Having said that, intra-burst frequency remains a strong candidate for the principal driver, as it is a canonical determinant of the direction of short-term and Hebbian plasticity, and the 50-fold difference between regimes is the largest of the differences. A controlled experiment varying frequency alone would be required to definitively attribute the effect. The central observation is robust to this uncertainty. Regardless of the precise combination of responsible parameters, the direction of stimulation-induced plasticity in these organoids was determined by experimental conditions that are frequently left unreported, rather than being a fixed property of the tissue.

\subsection{Mechanisms of the high-frequency depression}
The high-frequency depression had an informative internal structure. This depression was not a uniform weakening of the network, but a specific dissociation between the network's capacity to respond and its endurance in sustaining that response. A network that can still mount a near-full response when fresh has not lost neurons, synapses, or recording contacts. What it has lost is the ability to hold that response level across a session. The stimulation-naive control (612) reinforces this reading. At the same developmental age, and after the same time on the array, a single stimulation evoked the strongest response in the high-frequency dataset. Declining viability, oxygenation, or array contact over the recording period cannot account for a depression that spares the fresh response and is absent in the age-matched control.

\noindent Several non-exclusive mechanisms are consistent with this structure. The rapid within-session drop after the first burst, followed by a lower plateau, is the classic signature of short-term synaptic depression through depletion of the readily-releasable vesicle pool with incomplete recovery at the inter-burst interval [13]. The fact that the stimulation-naive control showed the steepest within-session decline on its first-ever session indicates this fast component is intrinsic and history-independent. The slower, across-day component;  the worsening of within-session sustainability and the contraction of the responding population accumulates only with repeated daily stimulation and is the candidate substrate for any lasting, experience-dependent change. Homeostatic synaptic downscaling in response to repeated strong drive [14, 15], activity-dependent shifts in excitation–inhibition balance, and metabolic or excitotoxic costs of repeated near-tetanic bursting are plausible contributors.

\noindent Critically, the effect was expressed as a change in how many units responded rather than how coherently they fired. The responding population contracted spatially (spread $\Sigma$ from 26 to 10) while its detrended coherence (PC1 $\approx 0.4 - 0.6$) was preserved. Repeated high-frequency stimulation thus removed units from the responsive pool, most plausibly those nearest threshold. This could be attributed to the decline in excitability or synaptic efficacy rather than the desynchronization of a core that remained. The depression is therefore best read as a functional, partially reversible, use-dependent adjustment of network excitability rather than as gradual structural decay.

\subsection{Mechanisms of the low-frequency facilitation}

Under 20 Hz burst stimulation, the first-burst response was consistently weaker than the session mean, and magnitude increased across bursts in every recording. This is consistent with facilitation in the frequency range associated with the induction of potentiation, in which repeated activation at tens of hertz progressively strengthens rather than depletes the evoked response. Whether this facilitation reflects genuine potentiation of synaptic efficacy, progressive recruitment of near-threshold units, or a combination cannot be resolved from the present measures. Distinguishing these would require the pharmacological and cross-scale approaches outlined in "Future work". 

\subsection{Implications for organoid biology}

Considered together, the two regimes describe networks that respond to repeated drive not passively but through active, use-dependent regulation, by narrowing and conserving under one regime and building under another. This regulatory flexibility is a recognizable motif in nervous systems, where activity-dependent and homeostatic mechanisms adjust responsiveness to keep networks within a workable dynamic range [15]. Observing this behavior in human cortical organoids with no sensory periphery, no behavioural output, and only weeks to a few months of development indicates that the machinery for use-dependent adjustment of network excitability is already present and engageable by patterned extracellular stimulation alone. It has been shown using molecular and synaptic read-outs that organoids possess the cellular building blocks of plasticity [20]. Our results add an additional network-level, functional signature explanation to this phenomenon. 

\noindent The spatial contraction under high-frequency stimulation is worth examining on its own. One might expect that repeated strong stimulation recruits more of the network over time. Instead, we observed that the array-wide early response narrowed to a small region. This may reflect a sharpening of which units respond, as a diffuse response pruned toward a smaller, more consistent one resembling the early stages of experience-dependent circuit refinement. Our design cannot establish that the surviving subnetwork is functionally selected rather than simply being the most excitable remainder, and we are explicit about that limit. However, it identifies a concrete and quantifiable target. The fact that the direction of these adjustments depends on stimulation frequency shows that these networks do not respond to activity in a single fixed way, and the response depends on how the tissue is stimulated.

\subsection{Implications for organoid intelligence}

Organoid intelligence rests on the use of stimulus-evoked activity as a substrate for computation, where patterned stimulation is delivered, the network's plastic response is read out, and that response is used to classify inputs or drive behaviour [11, 12, 25, 26]. This paradigm assumes, usually implicitly, that the evoked response is a stable and reproducible basis for such read-outs. Our results qualify that assumption in a specific and consequential way. The direction of the plastic change that repeated stimulation induces, whether the evoked response strengthens or weakens, and whether the responding network expands or contracts,  was not a fixed property of the tissue, but was determined by the stimulation regime and, potentially, the developmental stage. The property that organoid-intelligence applications depend upon is therefore the property that proved least stable across our conditions.

\noindent This has a direct bearing on reproducibility of a particular kind. We do not claim that individual organoid-intelligence results are incorrect. The concern is comparability across studies. If the sign and magnitude of stimulation-induced plasticity depend on parameters such as intra-burst frequency and amplitude, then two laboratories using nominally similar but quantitatively different stimulation protocols may obtain organoid responses that differ not just in degree but in direction, while describing their methods in terms too coarse to reveal the difference. Stimulation parameters in this field are frequently reported incompletely, as intra-burst frequency, pulse width, and precise developmental age are often omitted. Our data indicate that these are exactly the variables that determine whether a network depresses or facilitates. 

\noindent Our findings also offer a complementary reading of a phenomenon already reported in the field, i.e., trained improvements in organoid or culture performance can fade after a rest interval [25]. Such fading is naturally interpreted as a failure of memory retention. Our capacity-versus-endurance dissociation raises an additional possibility, stating that some fraction of a within-session performance change reflects the depletion and subsequent recovery of the network's endurance rather than the acquisition and loss of a task-specific state. Distinguishing genuine learning from the substrate's intrinsic, use-dependent, and partly reversible dynamics explicitly requires controlling for those dynamics. This could be achieved by comparing task-relevant stimulation against matched, task-irrelevant stimulation of equal intensity and temporal structure, so that any endurance cost is equated and only the task-specific component is remained.

\noindent The constructive implication is that reproducible organoid computing requires the stimulation regime and the developmental state of the tissue to be treated as first-class experimental variables, and where possible, standardized across studies.  

\subsection{Independent desynchronization under high-frequency stimulation}

Rather than being a general consequence of repeated stimulation, directional desynchronization specifically accompanied the depressing, high-frequency regime. We advance, as a hypothesis to be tested with larger samples, that progressive desynchronization is associated with the depressing regime and with prior stimulation history. The control's stability and the balanced low-frequency pattern both point that way potentially reflecting an accumulating disruption of the inhibitory or gap-junctional mechanisms that sharpen population timing [10]. Given the single control in the high-frequency regime, this remains a hypothesis.

\subsection{Limitations}

Our conclusions are subject to several limitations. The most important is that our two regimes differed in more than one parameter. Intra-burst frequency, pulse amplitude and pulse width all differed between the high- and low-frequency cohorts. We therefore cannot attribute the reversal in the sign of plasticity to frequency alone, however plausible, frequency remains as the principal driver. We also established that the direction of stimulation-induced plasticity depends on experimental conditions that are frequently unreported. A controlled experiment varying frequency while holding amplitude, pulse width, and developmental age fixed is required to isolate the responsible parameter, and is the natural next step.

\noindent Our sample sizes within each regime are modest. Findings within each regime are reported as reproducible, control-supported observations rather than population-level statistics. The single-stimulation, developmentally-matched control design applies only to the high-frequency regime. The low-frequency regime is controlled by stimulation-naive organoids rather than by a matched single-stimulation preparation, so the two regimes are not controlled identically.

\noindent Finally, as the evoked response is near-synchronous under the focal, single-line stimulation used throughout, our study cannot determine whether these preparations support structured multi-hop propagation under other stimulation geometries. It establishes only that they do not exhibit measurable propagation under the protocols examined here.

\subsection{Future work}

Several directions follow directly from these findings.

\begin{itemize}
    
\item The single most important is a controlled dissection of the parameters that co-varied here. Varying intra-burst frequency alone, holding amplitude, pulse width, and developmental age fixed would map the frequency at which the response crosses over from facilitation to depression. Extending this to a factorial variation of frequency, amplitude, and age would resolve their separate and combined contributions.

\item Whether the high-frequency depression fully reverses after a stimulation-free interval, and on what timescale, would distinguish a transient homeostatic adaptation from a durable reconfiguration [25]. The reversibility of the low-frequency facilitation could be probed in the same way.

\item Delivering two or more spatially distinct stimulation patterns, interleaved across trials, would allow a direct test of whether these organoids produce separable population responses to different inputs, and whether such separability is itself regime-dependent. 

\item Targeted pharmacological manipulation during each regime, e.g., perturbing inhibition or blocking specific receptors would connect the network-level phenomenology to cellular substrates and adjudicate among the candidate mechanisms of depression and facilitation. 

\end{itemize}

\noindent \textbf{Funding Declaration}: This study was supported by internal funding from the University of Southern Denmark.

\noindent \textbf{Data Availability}: Data are stored at the University of Southern Denmark's "sharepoint repository", and are available to the interested reader upon request. 

\noindent \textbf{Author Contribution}: ESN and HB conceptualized the study. ESN, AWM, JMB, VBV and HB designed the experiment. AWM, SIS, MRL and HB cultured the organoids. ESN and VCG performed data analysis. ESN, SIS, JMB, VBV, MRL and HB wrote the manuscript. All authors edited and approved the final manuscript.  

\noindent \textbf{Competing Interest}: There are no competing interests to report.

\bibliographystyle{unsrt}
\bibliography{references_verified}

\end{document}